\documentclass[conference]{IEEEtran}
\IEEEoverridecommandlockouts
\usepackage{amsmath,amssymb,amsfonts}
\usepackage{graphicx}
\usepackage[noend,linesnumbered,ruled]{algorithm2e}
\usepackage{algpseudocode}
\usepackage{cuted}
\usepackage{stfloats}   
\usepackage{physics}
\usepackage{comment}
\usepackage{cite}
\usepackage{tabularx,booktabs}

\usepackage{textcomp}
\usepackage{bbm}
\usepackage{xcolor}

\newcommand{\CN}{\mathcal{N}_{\mathbb{C}}}
\newcommand{\defeq}{\triangleq}

\newcommand{\Unif}{\mathrm{Unif}}

\def\BibTeX{{\rm B\kern-.05em{\sc i\kern-.025em b}\kern-.08em
    T\kern-.1667em\lower.7ex\hbox{E}\kern-.125emX}}
\begin{document}

\title{A Unified PHY–MAC Queuing Theoretical Framework for MU-MIMO Optimization}

\author{%
  \IEEEauthorblockN{Idriss Merah\IEEEauthorrefmark{1}\IEEEauthorrefmark{2},
  Michel Kieffer\IEEEauthorrefmark{2},
  Salah$\mbox{-}$Eddine Elayoubi\IEEEauthorrefmark{2},
  Thierry Clessienne\IEEEauthorrefmark{1} and
  Berna Sayrac\IEEEauthorrefmark{1}}%
  \IEEEauthorblockA{\IEEEauthorrefmark{1}Orange Research, 92320 Châtillon, France}%
  \IEEEauthorblockA{\IEEEauthorrefmark{2}Universit\'e Paris-Saclay, CentraleSup\'elec, CNRS, L2S, 91192 Gif\mbox{-}sur\mbox{-}Yvette, France}
 E-mail:\small
\{idriss.merah,michel.kieffer,salah-edine.elayoubi\}@centralesupelec.fr,

\small\{idriss.merah,thierry.clessienne,berna.sayrac\}@orange.com
}

\AddToHookNext{shipout/foreground}{%
  \put(0,-25){\makebox[\paperwidth][c]{\normalfont\fontsize{9}{11}\selectfont\color{red}%
    This manuscript has been accepted for presentation at the \textbf{IEEE GLOBECOM 2026 CONFERENCE.}}}%
  \put(0,-37){\makebox[\paperwidth][c]{\normalfont\fontsize{9}{11}\selectfont\color{red}%
    The final version of record will appear in the IEEE GLOBECOM 2026 Conference Proceedings and will be available via IEEE Xplore.}}%
}
\maketitle

\begin{abstract}
We propose a PHY-MAC analytical model for multi-cell Multi-User (MU) MIMO networks with flow-level traffic. This model  enables the analysis and optimization of MU-MIMO design parameters under realistic traffic dynamics. Each base station is modeled as a generalized processor-sharing queue with a state-dependent service rate, thereby capturing the coupling between MU scheduling, PHY-layer interference, and flow-level traffic. The distribution of the number of simultaneously scheduled users is approximated leveraging long-term channel statistics and a greedy grouping proxy. This yields a scheduler-aware service model and a load-coupled fixed-point system whose solution provides the BS activity levels, cell capacities, and queueing statistics. Building on this framework, we study the joint impact of antenna configuration and scheduler design, \emph{i.e.}, the number of simultaneously served users, on throughput and energy efficiency. Via simulation results, we  evaluate the proposed approximations and illustrate the associated throughput energy-efficiency tradeoffs.
\end{abstract}

\section{Introduction}\label{sec:intro}
Multi-user (MU) MIMO allows a base station (BS) to serve several user equipments (UEs) simultaneously, increasing throughput but also creating intra-cell interference at physical (PHY) level due to non-orthogonal channels. 
In practice, MU scheduling decisions depend on the number of active flows at the medium access control (MAC) layer. In turn, this affects the system capacity and consequently the flow completion times and impacts the number of active flows. 
This coupling between MU scheduling, capacity, and number of active flows motivates the design of a unified PHY-MAC analytical model for understanding the performance of the system and optimizing the MU-MIMO scheduling parameters for improving  the system capacity and energy efficiency.

Most MU-MIMO works remain primarily focused on the physical (PHY) layer, studying ergodic rates, capacity limits, or instantaneous scheduling and precoding decisions under implicit or saturated (full buffer) traffic assumptions \cite{ye2022double,chi2022gmu,he2023joint,hussein2024operating}. These studies provide valuable insights into transmission performance, but they do not explicitly capture how flow arrivals, departures, and queue states shape MU scheduling decisions over time. 

Traffic-aware studies are much fewer and they usually either stay at the packet or finite-buffer level or adopt simplified PHY models \cite{braga2021latency,bellalta2011queueing}. A few cross-layer contributions combine detailed transmission modeling with flow-level or queueing analysis, for example in coordinated multi-point transmission (CoMP) or in MU-MIMO systems with delay-oriented performance metrics \cite{vergne2010comp,raghu2024queueing}. Nevertheless, a tractable analytical framework for multi-cell MU-MIMO networks that jointly captures user scheduling, interference coupling, and flow-level traffic dynamics is still missing.

\subsubsection*{Contributions}

To address this gap, we develop, to the best of our knowledge, one of the first tractable PHY-MAC frameworks for multi-cell MU-MIMO networks, where each BS is modeled as a generalized processor-sharing (PS) queue with a state-dependent service rate. The framework captures the mutual dependence between flow-level traffic, MU scheduling, and both intra- and inter-cell interference. This interaction leads to a fixed-point problem whose solution yields the BS activity levels and enables the evaluation of the network capacities and queueing statistics.
We then show how this can be exploited to study and optimize the joint impact of the antenna configuration and the scheduler design, \emph{i.e.}, the orthogonality threshold for constructing the cluster of simultaneously served users, on network throughput and energy efficiency.

\subsubsection*{Notations}Scalars are in plain letters ($x$), vectors in bold lower-case ($\vb{x}$) and matrices in bold upper-case $(\vb{X})$. $||\cdot||$ is the $\ell_2$ norm, $|\cdot|$ denotes modulus, cardinality, area, or matrix determinant. $\boldsymbol{1}{\{a\}}$ is the indicator of statement $a$.  


\section{System model}
\label{sec:sys}

We now present the downlink (DL) MU-MIMO system model, including the network geometry, the channel model, the MU-MIMO user clustering algorithm, the SINR model, and the ergodic capacity. These quantities will be exploited in Section~\ref{sec:flowQ} for deriving the queuing model of BSs, the system capacity, and its energy efficiency.

\subsection{Network geometry}\label{subsec:geom}

Let $\Phi\subset\mathbb{R}^2$ be a homogeneous Poisson Point Process (PPP) of BS locations with intensity
$\lambda_{\mathrm{BS}}$, and $\phi$ a realization of $\Phi$. 
A generic BS located at $\vb{x}\in\phi$
is equipped with a uniform planar array (UPA) with $M\gg 1$ antenna elements (AE) (massive MIMO). 
UEs are distributed according to an independent homogeneous PPP
$\Psi$ with intensity $\lambda_{\mathrm{UE}}$. Consider a realization $\psi$ of $\Psi$. A generic UE located at
$\vb{y}\in\psi$ is equipped with a single antenna. UEs associate with their nearest BS. The service region of BS $\vb{x}$ is therefore its (Poisson-Voronoi) cell
\begin{equation}\label{eq:voronoi}
\mathcal{V}^{(\vb{x})} =
\left\{\vb{y}\in\mathbb{R}^2:\ \|\vb{x}-\vb{y}\|\le \|\vb{x}'-\vb{y}\|,\ \forall\,\vb{x}'\in\phi\right\}.
\end{equation}

\subsection{Channel model}

\begin{figure}[t]
  \centering
  \includegraphics[width=0.96\columnwidth]{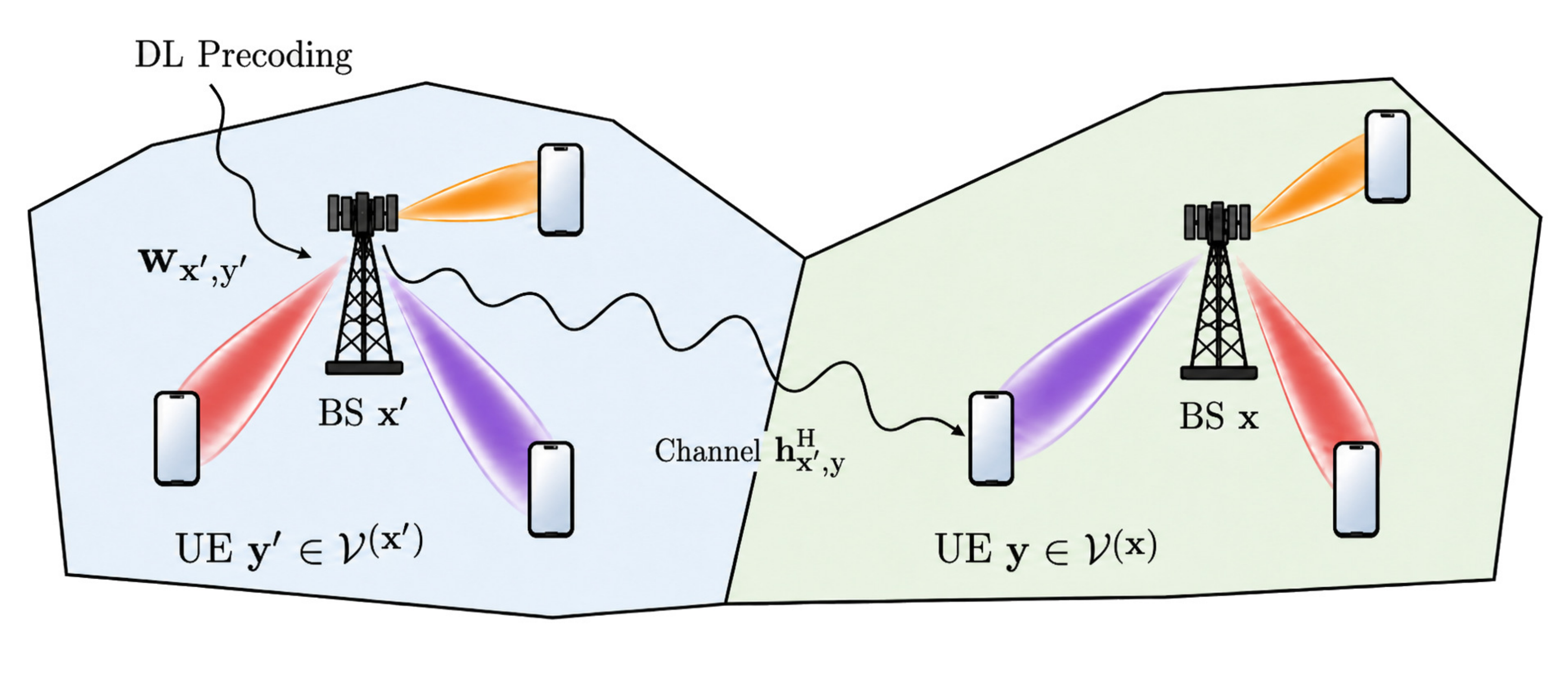}
  \caption{DL transmission in cells $\mathcal{V}^{(\vb{x})}$ and $\mathcal{V}^{(\vb{x'})}$: the channel from BS $\vb{x'}$  to UE $\vb{y}\in\mathcal{V}^{(\vb{x})}$ is $\vb{h}_{\vb{x',y}}$, the precoding vector of BS $\vb{x'}$ to UE $\vb{y'}$ is $\vb{w}_{\vb{x',y}}.$}
  \label{fig:mmimo_dl}
\end{figure}

Consider a UE $\vb{y}\in\psi$ served by BS $\vb{x}$, \emph{i.e.}, $ \vb{y} \in \mathcal{V}^{(\vb{x})}$. We model below the channel between this UE and an arbitrary BS $\vb{x}'$, possibly equal to $\vb{x}$, see Fig.~\ref{fig:mmimo_dl}. This channel model serves as the basis for the subsequent characterization of MU-MIMO scheduling and for the corresponding capacity analysis.

For simplicity, we consider a single flat-fading subcarrier and assume known channel second-order statistics. The channel from BS $\vb{x}'$ to UE $\vb{y} \in \mathcal{V}^{(\vb{x})}$ is modeled as
\begin{equation}\label{eq:channel}
\vb{h}_{\vb{x}',\vb{y}}
=\sqrt{\beta_{\vb{x}',\vb{y}}\chi_{\vb{x}',\vb{y}}}\,\widetilde{\vb{h}}_{\vb{x}',\vb{y}}
\in\mathbb{C}^M,
\end{equation}
where $\beta_{\vb{x}',\vb{y}}$ is the pathloss, $\chi_{\vb{x}',\vb{y}}\sim\mathrm{Log}\text{-}\mathcal{N}(0,\sigma_{\mathrm{SF}}^2)$ models lognormal shadow fading with variance $\sigma_{\mathrm{SF}}^2$, and $\widetilde{\vb{h}}_{\vb{x',y}} \in \mathbb{C}^M$ represents the fast fading component of the channel.

We model the fast fading using a position-dependent local double scattering.
Let $\lambda_{\mathrm c}=c/f_{\mathrm c}$ denote the carrier wavelength ($c$ is the light speed). The wave vector for an
arrival direction of azimuth $\theta\in[-\pi,\pi)$ and elevation
$\varphi\in[-\pi/2,\pi/2)$ is
\begin{equation}
\vb{k}(\theta,\varphi)=\tfrac{2\pi}{\lambda_{\mathrm c}} 
[
\cos\theta\cos\varphi,
\sin\theta\cos\varphi,
\sin\varphi]^\mathrm{T} \in \mathbb{R}^3.
\end{equation}
The steering vector of a UPA with $M$ AEs is
\begin{equation}
\vb{a}(\theta,\varphi)=\tfrac{1}{\sqrt M}
[
e^{\mathrm j\vb{k}(\theta,\varphi)^\mathrm{T}\vb{p}_0},
\dots,
e^{\mathrm j\vb{k}(\theta,\varphi)^\mathrm{T}\vb{p}_{M-1}}
]^\mathrm{T} \in \mathbb{C}^M,
\label{eq:array_response_main}
\end{equation}
where $(.)^\mathrm{T}$ is the transpose, $\vb{p}_m \in \mathbb{R}^3$ denotes the
position of the $m$-th AE on the array. The fast fading channel gain vector results then from the superposition of $L$ scattered rays
\vspace{-0.14cm} \begin{equation} \widetilde{\vb{h}}_{\vb{x'},\vb{y}} = \sum_{\ell=1}^{L} \alpha_{\vb{x',y}}^{(\ell)}\, \vb{a}({\theta}_{\vb{x',y}}^{(\ell)}, {\varphi}_{\vb{x',y}}^{(\ell)}) \in\mathbb{C}^{M}. \label{eq:finite_ray_channel} \end{equation}
\vspace{-0.23cm}


For the $\ell$-th path, $\alpha_{\vb{x}',\vb{y}}^{(\ell)}$ is an i.i.d. zero-mean complex reflection gain, with $\sum_\ell \mathbb{E}[|\alpha_{\vb{x}',\vb{y}}^{(\ell)}|^2]{=}1$. The scattering angles $\{\theta_{\vb{x}',\vb{y}}^{(\ell)},\varphi_{\vb{x}',\vb{y}}^{(\ell)}\}$ are i.i.d. around the nominal line of sight (LoS) direction $\{\theta_{\vb{x}',\vb{y}},\varphi_{\vb{x}',\vb{y}}\}$. At location $\vb{y}$, the local angular statistics of link $(\vb{x}',\vb{y})$ are described by the pdf $f_{\vb{x}',\vb{y}}(\theta,\varphi)$, centered on the LoS direction and parameterized by the azimuth and elevation spreads $\sigma_{\theta}$ and $\sigma_{\varphi}$. The finite-ray model in \eqref{eq:finite_ray_channel} is used in the simulations to generate channel realizations.

For the analytical developments of MU-MIMO user clustering in Section~\ref{sec:MUclus}, we consider a large $L$ and model $\widetilde{\vb{h}}_{\vb{x}',\vb{y}}$ as a zero-mean complex gaussian vector, \emph{i.e.}, $\widetilde{\vb{h}}_{\vb{x}',\vb{y}}
\sim \CN(\vb{0}_{M}, \vb{R}_{\vb{x',y}})$ with hermitian covariance matrix $\vb{R}_{\vb{x}',\vb{y}} \in \mathbb{C}^{M\times M}$ given by \cite{massivemimobook}
\begin{equation}
\vb{R}_{\vb{x'},\vb{y}}
=
\int_{-\pi}^{\pi}\int_{-\pi/2}^{\pi/2}
\vb{a}({\theta},
{\varphi})\vb{a}^\mathrm{H}({\theta},
{\varphi})\,
f_{\vb{x'},\vb{y}}({\theta},{\varphi})
\,d{\varphi}\,d{\theta}.
\label{eq:Rxy_integral}
\end{equation}

\subsection{User clustering for MU-MIMO}
\label{sec:MUclus}



In each time-frequency resource block (RB), BS $\vb{x}$ schedules a subset of UEs $\mathcal{U}^{(\vb{x})}\subset\mathcal{V}^{(\vb{x})}$ for simultaneous MU-MIMO transmission. 
Since the residual interference under linear precoding is driven by directional inner products, the grouping of UEs depends on the pairwise orthogonality of their channels.
Appendix~\ref{Ssec:SchedulerAbstraction} describes a greedy construction of $\mathcal{U}^{(\vb{x})}$, parameterized by an orthogonality threshold $\varepsilon$, in which a UE is added only if its channel is sufficiently orthogonal to that of the already selected UEs. 
As a result, the group size $I^{(\vb{x})}=|\mathcal{U}^{(\vb x)}|$ is random, conditioned on the number $N^{(\vb{x})}$ of active UEs in $\mathcal{V}^{(\mathbf{x})}$, with probability mass function (pmf)
\begin{equation}
\label{eq:pin}
p^{(\vb{x})}_{i,n}(\varepsilon) \defeq \mathbb{P}(I^{(\vb{x})}=i \mid N^{(\vb{x})}=n),
\end{equation}
the derivation of this pmf is detailed in Appendices~\ref{Ssec:IncreaseProbability} and~\ref{subsec:greedy}. The pmf of $N^{(\vb{x})}$ will be evaluated later, based on the flow level analysis of Section~\ref{sec:flowQ}.

\subsection{SINR and ergodic peak rate evaluation}\label{subsec:chan}

We introduce now the MU-MIMO PHY-layer signal model, the resulting Signal-to-Interference-plus-Noise-Ratio (SINR), and the corresponding ergodic peak rate.

For a given RB, when BS $\mathbf{x}$ schedules UEs in $\mathcal{U}^{(\vb{x})}$  with $I^{(\vb{x})}=i$, it precodes data symbols $\{s_{\mathbf{x},\vb{u}}\}_{\vb{u}\in\mathcal{U}^{(\vb{x})}}$ where $s_{\vb{x},\vb{u}}\sim \CN\!\left(0,{P^{(\vb{x})}}/{i_{\vb{}}}\right) \in \mathbb{C}$, $P^{(\vb{x})}$ is the transmit
power, and transmits 
\begin{equation}\label{eq:tx}
\vb{z}_{\vb{x}}
=\sum_{\vb{u}\in\mathcal{U}^{(\vb{x})}}\vb{w}_{\vb{x},\vb{u}}\, s_{\vb{x},\vb{u}},
\end{equation}
where $\vb{w}_{\mathbf{x},\vb{u}}\in\mathbb{C}^{M}$ is the linear precoding 
vector intended for UE $\vb{u}$. For a given RB, let $\delta(\mathbf{x})$
be the BS activity indicator, \emph{i.e.}, $\delta(\mathbf{x})=1$
if BS $\mathbf{x}$ serves at least one UE and $\delta(\mathbf{x})=0$
otherwise.
The signal received by UE at $\mathbf{y}\in\mathcal{U}^{(\vb{x})}$
is 
\begin{equation}\label{eq:rx}
\zeta_{\vb{y}}=
\vb{h}_{\vb{x},\vb{y}}^\mathrm{H}\vb{z}_{\vb{x}}
+\sum_{\vb{x}'\in\phi\setminus\{\vb{x}\}}\sqrt{\delta(\vb{x}')}\ \vb{h}_{\vb{x}',\vb{y}}^\mathrm{H}\vb{z}_{\vb{x}'}
+e_{\vb{y}},
\end{equation}
where $(.)^{\mathrm{H}}$ is the hermitian transpose and $e_{\mathbf{y}}\sim\CN(0,\sigma^{2})$ is some additive noise.  To evaluate the SINR, we need the intra-cell interference, averaged over the transmitted symbols,
\begin{equation}
\sum_{\mathbf{u}\in\mathcal{U}^{(\vb{x})}\setminus\{\mathbf{y}\}}
\frac{P^{(\vb{x})}}{i}
\left|\mathbf{h}^\mathrm{H}_{\mathbf{x},\mathbf{y}}\mathbf{w}_{\mathbf{x},\mathbf{u}}\right|^{2},
\label{eq:intracell}
\end{equation}
as well as the inter-cell interference. The latter depends on the BS loads, that themselves depend on the flow level dynamics. 

The mean activity (or load) of BS $\mathbf{x}$ is defined as 
\begin{equation}
{\Theta}^{(\mathbf{x})}=\mathbb{E}
[\delta(\mathbf{x})]=\mathbb{P}(N^{(\mathbf{x})}>0).\label{eq:activity}
\end{equation}
$\Theta^{(\vb{x})}$ is a random variable depending
on the UE PPP $\Psi$. 
The mean activity vector is ${\vb{\Theta}}=[{\Theta}^{(\mathbf{x})}]_{\mathbf{x}\in\phi}\in\mathbb{R}^{|\phi|}$. 
Until Section~\ref{sec:stationary}, ${\vb{\Theta}}$ is treated as known. Nevertheless, ${\vb{\Theta}}$ depends on the traffic and capacities. This dependence is solved using a set of system-level fixed point equations in Section~\ref{sec:stationary}.

Conditioned on the load vector ${\vb{\Theta}}$ and on the number of active UEs in interfering cells $\{n^{(\vb{x}')}\}_{\mathbf{x}'\neq\mathbf{x}}$, the inter-cell interference is then obtained by averaging over the transmitted symbols and over the interfering MU group size $i^{(\vb{x}')}$, with weights $p^{(\mathbf{x}')}_{i^{(\vb{x}')},\,n^{(\vb{x}')}}(\varepsilon)$. Hence,
the inter-cell interference is
\begin{equation}
\sum_{\mathbf{x}'\in\phi\setminus\{\mathbf{x}\}}
\hspace{-2mm}{\Theta}^{(\mathbf{x}')}
\sum_{i^{(\vb{x}')}=1}^{n^{(\vb{x}')}}
p^{(\mathbf{x}')}_{i^{(\vb{x}')},\,n^{(\vb{x}')}}(\varepsilon)
\hspace{-2mm}\sum_{\mathbf{u}'\in\mathcal{U}^{(\vb{x}')}}
\hspace{-1mm}\frac{P^{(\mathbf{x}')}}{i^{(\vb{x}')}}
\left|\mathbf{h}^{\mathrm{H}}_{\mathbf{x}',\mathbf{y}}\mathbf{w}_{\mathbf{x}',\mathbf{u}'}\right|^{2}.
\label{eq:intercell}
\end{equation}

\begin{figure*}[!b]
\vspace{-0.5cm}
\rule{\textwidth}{0.1pt} 
\begin{equation}\label{eq:SINR-inst}
\gamma^{(\vb{x})}_{n}(\vb{y}\mid \vb{{\Theta}},i)=
\frac{\displaystyle\frac{P^{(\vb{x})}}{i}\left|\vb{h}_{\vb{x},\vb{y}}^\mathrm{H}\vb{w}_{\vb{x},\vb{y}}\right|^2}{ \displaystyle
\sum_{\vb{u}\in\mathcal{U}^{(\vb{x})}\setminus\{\vb{y}\}}\hspace{-2mm}\frac{P^{(\vb{x})}}{i}\left|\vb{h}_{\vb{x},\vb{y}}^\mathrm{H}\vb{w}_{\vb{x},\vb{u}}\right|^2
+\hspace{-2mm}\sum_{\vb{x}' \in \phi \setminus\{\vb{x}\}}{\Theta}^{(\vb{x}')} \sum_{i^{(\vb{x}')}=1}^{{n^{(\vb{x}')}}} p^{(\vb{x'})}_{i^{(\vb{x}')},n^{(\vb{x}')}}(\varepsilon)\sum_{\vb{u}'\in\mathcal{U}^{(\vb{x}')}}\frac{P^{(\vb{x}')}}{i^{(\vb{x}')}}\left|\vb{h}_{\vb{x}',\vb{y}}^\mathrm{H}\vb{w}_{\vb{x}',\vb{u}'}\right|^2
+\sigma^2 }.
\end{equation}
\vspace{-2mm}
\end{figure*}
Then, for a MU group size $I^{(\vb{x})}=i$ and mean activity vector ${\vb{\Theta}}$, the SINR at UE $\vb{y}$ denoted $\gamma^{(\vb{x})}_{n}(\vb{y}\mid \vb{{\Theta}},i)$ is given in \eqref{eq:SINR-inst}. 
The achievable peak rate over bandwidth $W$ is then
\begin{equation}\label{eq:peakrate}
{C}^{(\vb{x})}_n(\vb{y}\mid\vb{{\Theta}}, i) = W\,\mathbb{E}_{\widetilde{\vb{h}}}\!\left[\log_2\!\big(1+\gamma^{(\vb{x})}_n(\vb{y}\mid\vb{{\Theta}},i)\big)\right].
\end{equation}

\section{Flow-level queueing and load coupling}\label{sec:flowQ}
\begin{algorithm}[!t]
\footnotesize
\caption{Unified PHY-MAC model }
\label{alg:fp}
\KwIn{BS set $\phi$, traffic parameters $(\lambda^{(\vb{x})},\bar F)$, MU cap $S$, threshold $\varepsilon$, tolerance $\eta$, max number of iterations $t_{\max}$; PHY parameters ($M, \vb{w}_{\vb{x},\vb{y}})$}
\KwOut{Activity vector ${\vb{\Theta}}^{\star}$ and derived performance metrics.}

  \tcp{\footnotesize Scheduling proxy: grouping probabilities}
  \ForEach{$\vb{x}\in\phi$}{
    Evaluate $\ \nu_{k,n}^{(\vb{x})}(\varepsilon)$ (with Monte Carlo over $\vb{y} \; \text{and}\; \mathcal{H}^{(k)}_{\vb{x}}$) using~\eqref{eq:Q_gaussian_integral_main} and~\eqref{eq:selected_hazard_main} \;
    Compute $T^{(\vb{x})}_{i,n}(\varepsilon)$ using~\eqref{eq:Ain_selected_hazard_main} and $p^{(\vb{x})}_{i,n}(\varepsilon)$, $\forall i \leq S$ using~\eqref{eq:pin_selected_hazard_main}\;
  }
   \tcp{\footnotesize Fixed-Point Iterations}
  Initialize ${\vb{\Theta}}_{0}\in[0,1]^{|\phi|}$ (\emph{e.g.}, ${\Theta}_{0}^{(\vb{x})}=1$ for all $\vb{x}$)\;
\For{$t=0,1,\ldots,t_{\max}-1$}{
  \tcp{ \footnotesize PHY: SINR and ergodic peak rates}
  \ForEach{$\vb{x}\in\phi$}{
    \For{$i=1,\ldots,m$}{
      Compute $\gamma^{(\vb{x})}_{n}(\vb{y}\mid {\vb{\Theta}}_{t},i)$ for $\vb{y}\in\mathcal{V}^{(\vb{x})}$ using~\eqref{eq:SINR-inst}\;
      Compute corresponding ergodic peak rate ${C}_n^{(\vb{x})}(\vb{y}\mid{\vb{\Theta}}_{t},i)$ using~\eqref{eq:peakrate}\;
    }
  }

  \tcp{\footnotesize Queuing: stationary distributions}
  \ForEach{$\vb{x}\in\phi$}{
    Compute $\overline C^{(\vb{x})}_n({\vb{\Theta}}_{t})$ via~\eqref{eq:Cxn}~\eqref{eq:Cbar-harm}\;
    Compute $\mu^{(\vb{x})}_n({\vb{\Theta}}_{t})$ using~\eqref{eq:mu_n} and $\pi^{(\vb{x})}_0({\vb{\Theta}}_{t})$ using~\eqref{eq:balance}\;
    Update ${\Theta}_{t+1}^{(\vb{x})} \leftarrow 1-\pi^{(\vb{x})}_0({\vb{\Theta}}_{t})$ using~\eqref{eq:fixedpoint}\;
  }

  \If{$\|{\vb{\Theta}}_{t+1}-{\vb{\Theta}}_{t}\|_{\infty}\le \eta$}{ $\mathbf{break}$ \tcp{\footnotesize Stopping criterion}}
}
Return ${\vb{\Theta}}^{\star}={\vb{\Theta}}_{t+1}$\;
\end{algorithm}

In this section, we derive the flow-level capacity of the network based on the ergodic rate in \eqref{eq:peakrate}. We first introduce the finite-buffer traffic model and then model each BS as a generalized PS queue, whose state-dependent service rate is governed by the MU-MIMO scheme. Then, system-level fixed-point equations are established to capture the inter-cell load coupling induced by interference.
\subsection{Flow-level traffic}\label{subsec:traffic}

As indicated in Section~\ref{subsec:geom}, UE locations are realizations of the PPP $\Psi$ of intensity $\lambda_{\mathrm{UE}}$. 
Each UE independently requests DL flows modeled as a Poisson process with rate $\lambda_{\mathrm{flow/UE}}$ [flow/s]. The average size of a flow is $\overline{F}$. For a given realization $\psi$ of $\Psi$, the aggregate flow arrival process in cell $\mathcal{V}^{(\vb{x})}$ is therefore Poisson with rate $\lambda^{(\mathbf{x})}=\lambda_{\mathrm{flow/UE}}|\psi\cap\mathcal{V}^{(\vb{x})}|$. We adopt the mean-field approximation by considering $\mathbb{E}_\Psi[|\Psi\cap\mathcal{V}^{(\vb{x})}|]=\lambda_{\mathrm{UE}}|\mathcal{V}^{(\vb{x})}|$ (\emph{i.e}., mean over $\Psi$), leading to $\lambda^{(\mathbf{x})}\approx\lambda_{\mathrm d}|\mathcal{V}^{(\vb{x})}|$, with $\lambda_{\mathrm d}=\lambda_{\mathrm{UE}}\lambda_{\mathrm{flow/UE}}$ [flows/s/m$^2$]. 

In each cell, the BS is then modeled as a PS queue. However, due to MU-MIMO, multiple UEs can be served simultaneously on the same RB. The BS $\vb x$ is then modeled as a generalized M/G/1-PS queue whose service rate depends on the state $N^{(\vb{x})}$, represented by the number of active UEs.

\subsection{State-dependent MU-MIMO service rate}\label{subsec:mueff}
Assume that \(N^{(\vb{x})}=n\) UEs are active in cell \(\mathcal{V}^{(\mathbf{x})}\) and that each UE is scheduled during a fraction \(1/n\) of the time. With MU-MIMO, when a UE $\vb y$ is scheduled, all UEs of its group $\mathcal{U}^{(\vb x)}$ are served simultaneously. So each UE in a MU group of size $i$ is served $i$ times more often than in the single-user case. Hence, 
the average throughput of a UE at \(\mathbf{y}\) is
\begin{equation}\label{eq:Cxn}
 \frac{1}{n}C^{(\vb{x})}_{n}(\vb{y}\mid\vb{\Theta}) = \sum_{i=1}^{n} \ p^{(\vb{x})}_{i,n}(\varepsilon)\ \frac{i}{n}C^{(\vb{x})}_{n}(\vb{y}\mid\vb{\Theta},i).
\end{equation}
According to \cite{Bonald2003MobiCom}, the aggregated cell capacity
is given by
\begin{equation}\label{eq:Cbar-harm}
{\overline C^{(\vb{x})}_{n}(\vb{{\Theta}})}
=\left(\frac{1}{|\mathcal{V}^{(\vb{x})}|}\int_{\mathcal{V}^{(\vb{x})}}\frac{d\vb{y}}{C^{(\vb{x})}_n(\vb{y}\mid\vb{{\Theta}})}\right)^{-1},
\end{equation}
and the aggregated service rate for BS $\vb x$ with $n$ active UEs is
\begin{equation}\label{eq:mu_n}
\mu^{(\vb{x})}_{n}(\vb{{\Theta}})=\overline C^{(\vb{x})}_{n}(\vb{{\Theta}})/\overline F.
\end{equation}

\subsection{Stationary distribution and system-level fixed point}\label{sec:stationary}

The number of active UEs in $\mathcal{V}^{(\mathbf{x})}$
can be modeled as a birth-death chain with birth rate $\lambda^{(\mathbf{x})}$ and death rate $\mu^{(\mathbf{x})}_{n}(\vb{{\Theta}})$. The steady-state probability
$\pi^{(\mathbf{x})}_{n}(\vb{{\Theta}})=\mathbb{P}(N^{(\vb{x})}=n)$ is \cite{Bonald2003MobiCom}
\begin{equation}
\pi^{(\mathbf{x})}_{n}(\vb{{\Theta}})=\pi^{(\mathbf{x})}_{0}(\vb{{\Theta}})\prod^{n}_{j=1}\frac{\lambda^{(\mathbf{x})}}{\mu^{(\mathbf{x})}_{j}(\vb{{\Theta}})}.\label{eq:pi_n}
\end{equation}
As $\sum^{\infty}_{n=0}\pi^{(\mathbf{x})}_{n}=1$, using \eqref{eq:pi_n}, one gets
\begin{equation} 
\pi^{(\mathbf{x})}_{0}(\vb{{\Theta}})=\left(1+\sum^{\infty}_{n=1}\prod^{n}_{j=1}\frac{\lambda^{(\mathbf{x})}}{\mu^{(\mathbf{x})}_{j}(\vb{{\Theta}})}\right)^{-1}.\label{eq:balance}
\end{equation}

In practical MU-MIMO, at most $S$ UEs are scheduled simultaneously, the limiting capacity $\overline{C}^{(\vb{x})}_S(\vb{{\Theta}})$ is deduced from \eqref{eq:Cxn} and \eqref{eq:Cbar-harm} considering $p_{i,n}^{(\vb x)}{=}0 \; \forall i>S$. Then, \eqref{eq:balance} becomes
\begin{equation}\label{eq:pi0closed}
  \pi_0^{(\vb{x})}(\vb{{\Theta}}){=}\left(1{+}\sum_{n=1}^S \prod^{n}_{j=1}\frac{\lambda^{(\mathbf{x})}}{\mu^{(\mathbf{x})}_{j}(\vb{{\Theta}})}{+}\frac{\rho^{(\mathbf{x})}_S}{1-\rho^{(\mathbf{x})}_S}\prod^{S}_{j=1}\frac{\lambda^{(\mathbf{x})}}{\mu^{(\mathbf{x})}_{j}(\vb{{\Theta}})}\right)^{\hspace{-0.5mm}-1}
\end{equation}
where $\textstyle\rho^{(\mathbf{x})}_S(\vb{{\Theta}})={\lambda^{(\mathbf{x})}}/{\mu^{(\mathbf{x})}_{S}(\vb{{\Theta}})}$ is the load for the saturated MU-MIMO group size $S$. 

Combining \eqref{eq:activity} and \eqref{eq:pi0closed}, the mean activities
of BSs are 
\begin{equation}
{\Theta}^{(\mathbf{x})}=1-\pi^{(\mathbf{x})}_{0}(\vb{{\Theta}}), \;\; \forall \vb{x} \in \phi.\label{eq:fixedpoint}
\end{equation}
This is a system of equations in the unknown vector $\vb{\Theta}$, which can be solved by fixed-point iterations \cite{Siomina2012LoadCoupling}. 

Algorithm~\ref{alg:fp} summarizes the resulting unified workflow to evaluate $\vb{\Theta}$. First, the MU grouping probabilities are evaluated, then the PHY-layer SINR and peak rates. Then, the queuing variables and BS activity are updated until convergence, which closes the PHY-MAC load-coupling.

\subsection{Performance metrics}
\label{subsec:EE}


After convergence of Algorithm~1, we evaluate the performance metrics, omitting $\vb{\Theta}$ to lighten notations. These metrics depend on the MU-MIMO design parameters: the orthogonality threshold $\varepsilon$ and the number of AEs $M$.

The average flow throughput, using Little law, is
\begin{equation}\label{eq:avg_throughput}
    \overline{C}^{(\vb{x})}(\varepsilon,M)=\frac{\lambda^{(\vb{x})} \overline{F}}{\mathbb{E}[{N}^{(\vb{x})}]}=\frac{\lambda^{(\vb{x})}\overline{F}}{\textstyle\sum_n n \pi_{n}^{(\vb{x})}}
\end{equation}
where the average number of active UEs in $\mathcal{V}^{(\vb{x})}$ is
\begin{align}
\mathbb{E}[N^{(\vb{x})}]=&\pi^{(\vb{x})}_0\Bigg(
\sum_{n=1}^S n \prod^{n}_{j=1}\frac{\lambda^{(\mathbf{x})}}{\mu^{(\mathbf{x})}_{j}}\Bigg.\nonumber\\
&\Bigg.+\frac{\rho_S^{(\vb{x})}(S(1-\rho_S^{(\vb{x})})+1)}{(1-\rho_S^{(\vb{x})})^2}\prod^{S}_{j=1}\frac{\lambda^{(\mathbf{x})}}{\mu^{(\mathbf{x})}_{j}}
\Bigg).\label{eq:En}
\end{align}

To assess the joint impact of $\varepsilon$  and $M$ we define the network energy-efficiency (EE) as
\begin{equation}
\mathrm{EE}(\varepsilon,M)
=
\frac{\sum_{\vb{x}\in\phi} R_{\mathrm{eff}}^{(\vb{x})}(\varepsilon,M)}{
\sum_{\vb{x}\in\phi} P_{\mathrm{avg}}^{(\vb{x})}(\varepsilon,M)},
\label{eq:EE_main_paper}
\end{equation}
where for BS $\vb{x}$, $P_{\mathrm{avg}}^{(\vb{x})}$ is the average power consumption and $R_{\mathrm{eff}}^{(\vb{x})}$ is the \textit{effective} average rate within the cell defined as \begin{equation}
R_{\mathrm{eff}}^{(\vb{x})}(\varepsilon,M)
=
\mathbb{P}_{\mathrm{cov}}^{(\vb{x})}(\tau;\varepsilon,M).
\overline C^{(\vb{x})}(\varepsilon,M),
\label{eq:Reff_paper}
\end{equation}
where
\begin{equation}
    \mathbb{P}_{\mathrm{cov}}^{(\vb{x})}(\tau){=}\displaystyle\frac{1}{|\mathcal V(\vb{x})|} 
\int_{\mathcal V(\vb{x})}\sum_{n}\pi^{(\vb{x})}_{n}\sum_{i\leq S}p^{(\vb{x})}_{i,n}
\mathbb{P}(\gamma^{(\vb{x})}_{{n}}(\vb y|i)\ge \tau) d\vb{y}
\label{eq:coverage}
\end{equation}
denotes its coverage probability, \emph{i.e.}, the probability that the received SINR exceeds some target $\tau$. For the power consumption, we use a simple sleep/active model  \cite{Holtkamp2013}.
\begin{equation}
P_{\mathrm{avg}}^{(\vb{x})}(\varepsilon,M)
=
(1-\overline\Theta^{(\vb{x})}).P_{\mathrm{off}}
+
\overline\Theta^{(\vb{x})}.P_{\mathrm{on}}^{(\vb{x})}(\varepsilon,M),
\label{eq:Pavg_paper}
\end{equation}
 where $\overline\Theta^{(\vb{x})}=\mathbb{E}_{\Psi}[\Theta^{(\vb{x})}]$,  $P_{\mathrm{off}}$ is the idle-mode power, and $P_{\mathrm{on}}^{(\vb{x})}$ is the active-mode power. We assume maximum ratio transmission (MRT) precoding: 
 $\vb{w}_{\vb{x},\vb{y}}=\vb{h}_{\vb{x},\vb{y}}/||\vb{h}_{\vb{x},\vb{y}}||$. We adopt a simplified BS power model given by
\begin{equation}
P_{\mathrm{on}}^{(\vb{x})}(\varepsilon,M)=P_0+M P_{\mathrm{ant}}
+ \frac{P^{(\vb{x})}}{\eta_{\mathrm{PA}}} +
\kappa_{\mathrm{MRT}}\,M\,\overline i^{(\vb{x})}(\varepsilon,M),
\label{eq:Pon_paper}
\end{equation}
where $P_0$ is the load-independent active-mode power, $P_{\mathrm{ant}}$ is the per-AE circuit power, $\eta_{\mathrm{PA}}$ is the power-amplifier efficiency. The lumped stream-dependent MRT processing-power term $\kappa_{\mathrm{MRT}}M\overline i^{(\vb{x})}(\varepsilon,M)$ captures additional baseband overhead, with $\kappa_{\mathrm{MRT}}$ expressed in W per AE-stream. The average scheduled MU group size is
\begin{equation}
\overline i^{(\vb{x})}(\varepsilon,M) 
= \sum_{n\ge 1}\pi_n^{(\vb{x})}
\sum_{i=1}^{\min(n,S)} i\,p_{i,n}^{(\vb{x})}(\varepsilon).
\end{equation}

The model in \eqref{eq:Pavg_paper}-\eqref{eq:Pon_paper} is intentionally simple. In particular, the BS duty cycle is captured by $\overline\Theta^{(\vb{x})}$, while additional intra-active load scaling is neglected. This is consistent with our RB-level MU-MIMO model, where a non-empty BS transmits with total power $P^{(\vb{x})}$, and the scheduler impact is mainly reflected through the average MU group size $\overline i^{(\vb{x})}$. The resulting metric \eqref{eq:EE_main_paper} is used to identify throughput-EE tradeoffs. 

\subsection{Maximization of the energy efficiency}

The value of $\varepsilon$ and the number of AEs maximizing the EE are obtained by solving the following optimization problem
\begin{equation}
\begin{aligned}
(\varepsilon^{\star},M^{\star})
\in \arg\max_{\varepsilon \in [0,1),\, M \in \mathcal{M}}
& \ \mathrm{EE}(\varepsilon,M).
\end{aligned}
\label{eq:EE_optimization}
\end{equation}
Here, $\mathcal{M}$ denotes the set of considered UPA configurations, with $M=M_{\text{V}}\times M_{\text{H}}$, where $M_{\text{V}}$ and $M_{\text{H}}$ are the numbers of vertical and horizontal AEs.

\section{Simulation results}
\label{Sec:Simulations}
\subsection{Simulation setup}
We simulate an elastic traffic in a Urban macro (Uma) scenario on a focus area $\mathcal{S}=[-800,800]~\text{m}^2$. To mitigate edge effects, we add an averaged out-of-area BSs interference correction term using Campbell theorem as in \cite{idriss}.

BSs follow a PPP with intensity $\lambda_{\mathrm{BS}}{=}4~\mathrm{BSs/km}^2$. Each BS is equipped UPA of omnidirectional elements, with spacing $d{=}\lambda_c/2$ and height $h_{\mathrm{BS}}{=}25$ m. A single BS PPP realization with $|\phi|{=}11$ is considered. All BSs transmit with power $P^{(\vb{x})}{=}20$ W. The UE PPP has intensity $\lambda_{\mathrm{UE}}=133~\mathrm{UEs/km}^2$ which gives on average $\lambda_{\text{UE}}/\lambda_{\text{BS}} \approx 35$ active UEs per BS, the UE heights are taken to be $h_{\text{UE}}=1.5$m

We consider bandwidth $W{=}90$ MHz at carrier frequency $f_c{=}3.5$~GHz, with DL noise variance $\sigma^2_{\mathrm{DL}}{=}-94.46$ dBm. 
The pathloss is modeled as $-32.5-20\log_{10}(f_c/1\,\mathrm{GHz})-30\log_{10}(d_{3\mathrm D}/1\,\mathrm m)$, with spatially correlated shadowing of standard deviation $\sigma_{\mathrm{SF}}{=}4$ dB. $\{\theta^{(\ell)},\varphi^{(\ell)}\}$ and $\alpha^{(\ell)}$ are drawn using Laplacian power angular spectrum with $\sigma_\theta{=}55^\circ$ and $\sigma_\varphi{=}8^\circ$.  
We set the SINR minimal decodability threshold to $\tau{=}-6.7$ dB and an error tolerance $\eta{=}10^{-4}$ for the fixed-point iterations. 
Spatial integrals are approximated by Riemann sums. The average flow size is $\overline{F} =15$ Mbits and $\lambda_{\mathrm{flow/UE}}=0.1$ flow/s/UE, corresponding to a traffic density $\lambda_{\mathrm d}\overline{F}= 200$ Mbit/s/km$^2$ and the max MU group size is $S=20$. For the power model, we use $P_0=80$ W, $P_{\mathrm{ant}}=1$ W/AE, $P_{\mathrm{off}}=50$ W, $\eta_{\mathrm{PA}}=0.39$ and $\kappa_{\mathrm{MRT}}=0.1$ W/AE-stream.

Results are averaged over $N_{\mathrm{real}}{=}100$ UE PPP realizations and $N_{\mathrm{MC}}{=}1000$ channel realizations per UE PPP realization.

\begin{figure}[htpb]
\centering
\includegraphics[width=0.87\linewidth]{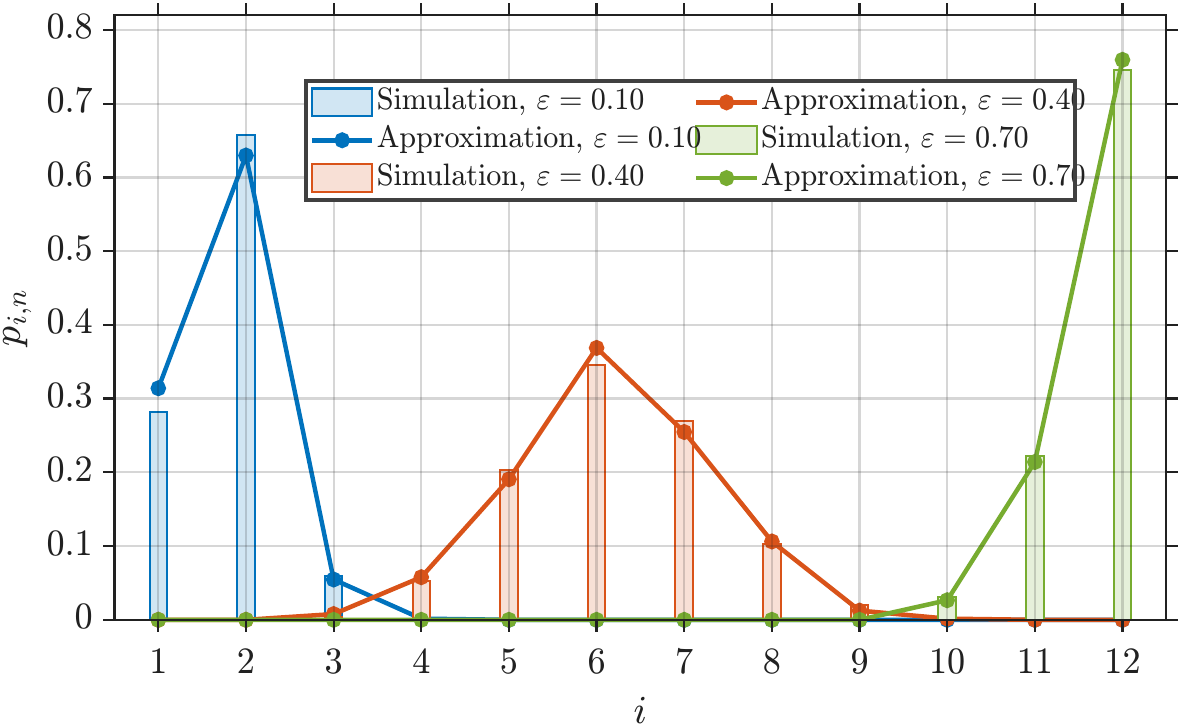}
\caption{Pmf $p_{i,n}$: Simulation vs approximation \eqref{eq:pin_selected_hazard_main} for different values of $\varepsilon$ when $n=12$, $S=20$, and $M=6 \times 4$ AEs}
\label{fig:PMF}
\end{figure}

\subsection{Results and discussion}
\begin{figure}[t]
\centering
\includegraphics[width=0.87\linewidth]{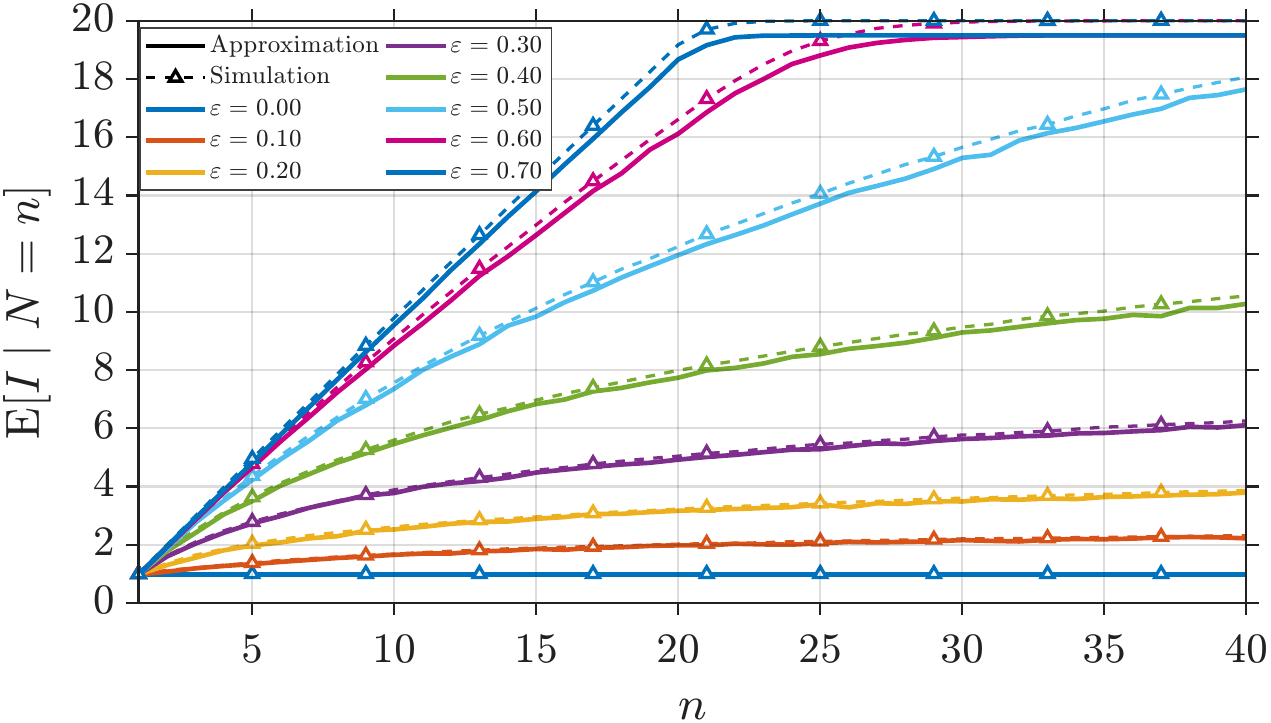}
\caption{Expected MU group size $\mathbb{E}[I{\mid}N=n]$ via simulation and using \eqref{eq:pin_selected_hazard_main} for different $\varepsilon$ when $S=20$ and $M=6\times4$ AEs}
\label{fig:rank}
\end{figure}

\begin{figure}[t]
\centering
\includegraphics[width=0.87\linewidth]{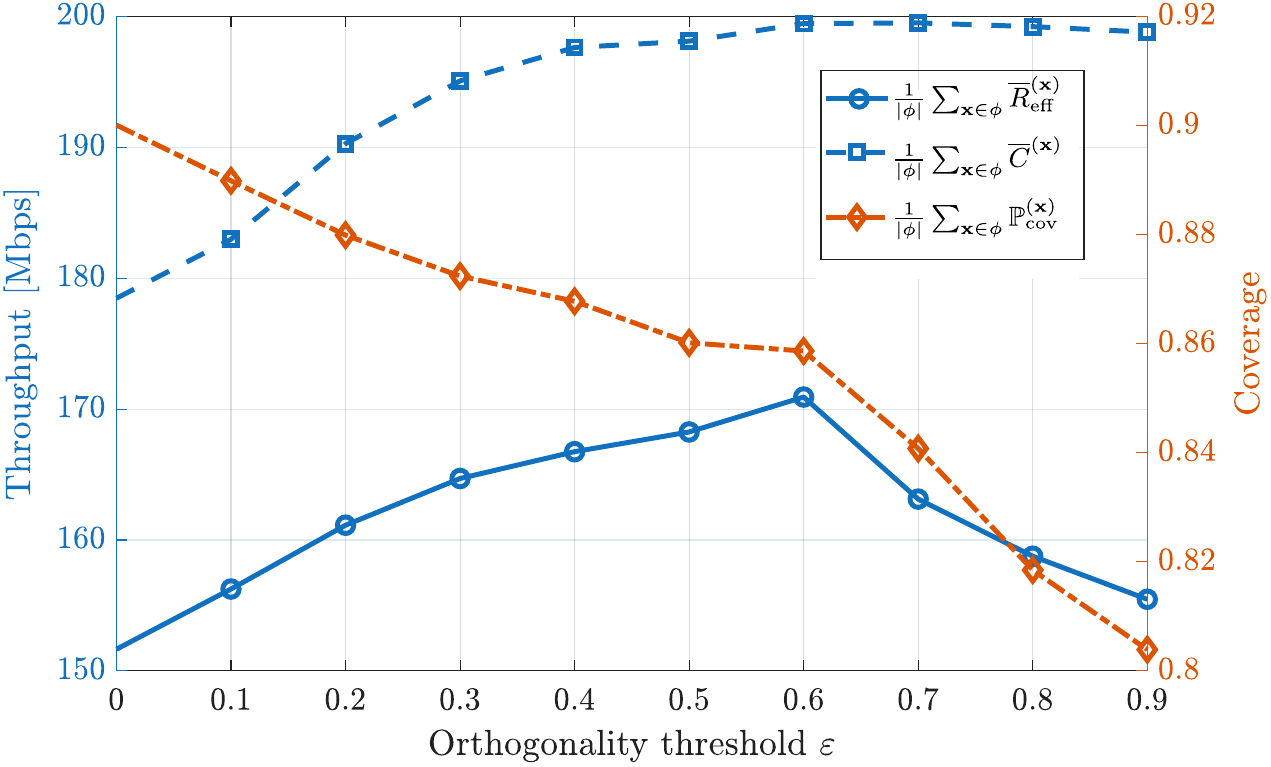}
\caption{Average over BSs of throughput \eqref{eq:avg_throughput}, effective throughput \eqref{eq:Reff_paper} and coverage \eqref{eq:coverage} vs threshold $\varepsilon$, for $M=6\times4$ and $S=20$}
\label{fig:rho}
\end{figure}

\begin{figure}[t]
\centering
\includegraphics[width=0.87\linewidth]{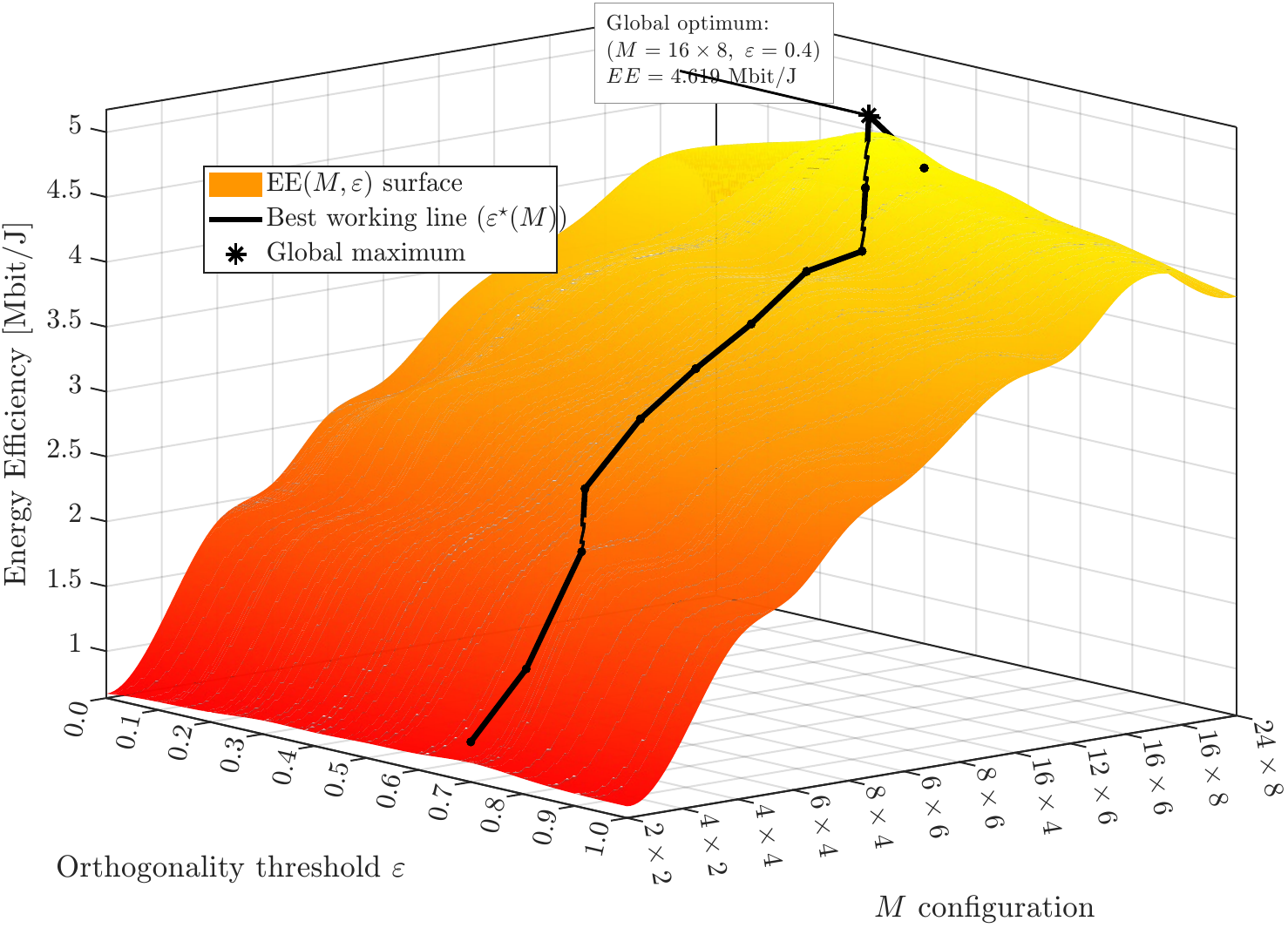}
\caption{Energy efficiency \eqref{eq:EE_main_paper} as a function of $\varepsilon$ and number $M$ for $S=20$ and traffic density of 200 Mbps/Km$^2$}
\label{fig:cdf}
\end{figure}

Fig.~\ref{fig:PMF} compares the MU group size pmf $p_{i,n}^{(\vb x)}$ obtained by Monte-Carlo (MC) simulations and by \eqref{eq:pin_selected_hazard_main} when $n{=}12$, $S{=}20$, and $M{=}6\times4$ AEs, showing an excellent match. Fig.~\ref{fig:rank} shows the evolution of the expected MU group size $\mathbb{E}[I{\mid}N{=}n]$ as a function of $n$ for different values of $\varepsilon$ obtained again by MC simulations and using \eqref{eq:pin_selected_hazard_main}. The match is also very good. For small values of $\varepsilon$, $\mathbb{E}[I{\mid}N{=}n]$ tends to saturate to values much less than $S$. Larger MU group sizes are only obtained for $\varepsilon\ge0.4$, but the channels of UEs in such groups are far from being orthogonal. The single-user baseline is obtained for $\varepsilon=0$, where $\mathbb{E}[I{\mid}N{=}n]{=}1$ for all $n$. Note that only one MU group is scheduled per RB; active UEs not included in this group are served in other RBs through the PS mechanism. 

Fig.~\ref{fig:rho} shows the flow throughput 
$\overline{C}^{(\vb{x})}$ of \eqref{eq:avg_throughput}, the 
coverage probability $\mathbb{P}_{\mathrm{cov}}^{(\vb{x})}(\tau)$ of \eqref{eq:coverage}, and the effective average rate $R_{\mathrm{eff}}^{(\vb{x})}$
of \eqref{eq:Reff_paper}, averaged over the network, as a function of $\varepsilon$, when $M=6 \times 4$.   
Increasing $\varepsilon$ first improves the average throughput due to spatial multiplexing. Compared with the single-user case ($\varepsilon=0$), the effective throughput increases 
and reaches a maximum gain of about 11\% around $\varepsilon=0.6$. For larger $\varepsilon$, the throughput gain becomes limited, consistently with the MU group size saturation observed in Fig.~\ref{fig:rank} for $n=30-35$ when increasing $\varepsilon$ beyond $0.5$. The coverage probability keeps decreasing due to stronger intra-cell interference. Consequently, the effective throughput is maximized for $\varepsilon=0.6$. 

Finally, Fig.~\ref{fig:cdf} shows the EE \eqref{eq:EE_main_paper} versus $\varepsilon$ and $M$. The EE increases with $M$ while array and multiplexing gains dominate, then decreases when the additional circuit and processing power becomes too costly. In this scenario, the best operating region $\varepsilon^*(M)$ is around $\varepsilon=0.4$-$0.7$, where throughput, coverage, and EE are jointly balanced. The optimum is obtained at $(\varepsilon^\star,M^\star)=(0.4,16\times8)$, with an EE of approximately $4.62$ Mbit/J. This confirms that MU-MIMO design should not maximize throughput alone, but jointly account for coverage degradation and power consumption.

\section{Conclusion}
We presented an analytical model for multi-cell MU-MIMO, accounting for both physical layer mechanisms and flow-level dynamics. Each BS is modeled as a state-dependent PS queue, whose service rate depends on MU-MIMO throughput and thus on the availability of sufficiently orthogonal users for simultaneous transmission. Inter-cell interference coupling is captured through system-level fixed-point equations. The model is then exploited to optimize system capacity and energy efficiency via the selection of the antenna configuration and the MU-MIMO orthogonality threshold.

\subsubsection*{Acknowledgments}
This work was supported by the Sustainable 6G Chair at CentraleSupélec, funded by Orange and by the France 2030 - INTENTION-6G project.

\bibliographystyle{IEEEtran}

{

}

\appendix

In this appendix, we evaluate the pmf $p^{(\vb{x})}_{i,n}(\varepsilon)$ introduced in \eqref{eq:pin}. Section~\ref{Ssec:SchedulerAbstraction} describes the greedy construction of $\mathcal U^{(\vb x)}$, Section~\ref{Ssec:IncreaseProbability} evaluates the probability of adding a new UE at each step, and Section~\ref{subsec:greedy} derives the pmf of $I^{(\vb x)}$ knowing $ N^{(\vb x)}$.

\subsection{Scheduler abstraction}
\label{Ssec:SchedulerAbstraction}

For a given channel realization, starting from an active UE $\vb y\in \mathcal V(\vb x)$, the set of scheduled UEs $\mathcal U^{(\vb x)}$ is built iteratively starting from 
$\mathcal U^{(\vb x)}_1{=}\{\vb y\}$ and $\mathcal A^{(\vb x)}_{1}{=}(\psi\setminus\{\vb y\})\cap \mathcal V^{(\vb x)}$. For $k\ge2$,
\begin{equation}
\mathcal A^{(\vb x)}_{k}
=
\left\{
\vb u\in \mathcal A^{(\vb x)}_{k-1}\;:
\max_{\vb v\in \mathcal U^{(\vb x)}_{k-1}} 
\frac{|\widetilde{\vb h}_{\vb x,\vb v}^{\mathrm{H}}\widetilde{\vb h}_{\vb x,\vb u}|}
{\|\widetilde{\vb h}_{\vb x,\vb v}\|\,\|\widetilde{\vb h}_{\vb x,\vb u}\|}
\le \varepsilon
\right\},
\label{eq:Ax}
\end{equation}
If $\mathcal A^{(\vb x)}_{k}\neq\emptyset$, the next scheduled UE is
\begin{equation}
\vb u_{k}\in
\arg\min_{\vb u\in \mathcal A^{(\vb x)}_{k}}
\left(\max_{\vb v\in \mathcal U^{(\vb x)}_{k-1}}
\frac{|\widetilde{\vb h}_{\vb x,\vb v}^{\mathrm{H}}\widetilde{\vb h}_{\vb x,\vb u}|}
{\|\widetilde{\vb h}_{\vb x,\vb v}\|\,\|\widetilde{\vb h}_{\vb x,\vb u}\|}\right),
\label{eq:uk}
\end{equation}
and then
\begin{equation}
\mathcal A^{(\vb x)}_{k}
=
\mathcal A^{(\vb x)}_{k}\setminus\{\vb u_{k}\}\text{ and }
\mathcal U^{(\vb x)}_{k}
=
\mathcal U^{(\vb x)}_{k-1}\cup\{\vb u_{k}\}.
\label{eq:Uxk}
\end{equation}
The procedure ends when no admissible UE remains or when $S$ UEs have been selected. The final scheduled set is $\mathcal U^{(\vb x)}$.

\subsection{Probability to increase the size of $\mathcal U^{(\vb x)}_{k}$}
\label{Ssec:IncreaseProbability}

Consider a UE at $\vb y\in\mathcal V^{(\vb x)}$ with channel covariance matrix $\vb R_{\vb x,\vb y}$, and assume that $\vb y\notin\mathcal U^{(\vb x)}_{k}$, where $\mathcal U^{(\vb x)}_{k}$ contains the $k$ first selected UEs and
$\mathcal{\widetilde{H}}^{(\vb x)}_{k}=\{\widetilde{\vb{h}}_{\vb x,\vb u}\}_{\vb u\in\mathcal U^{(\vb x)}_{k}}$.
We evaluate
\begin{equation}
\mathbb P\left( \vb y \in \mathcal A^{(\vb x)}_{k+1}
\mid \mathcal{U}_{k}^{(\vb x)}\right)
=
\mathbb P\!\left(
\textstyle{\frac{
|\widetilde{\vb{h}}_{\vb x,\vb y}^\mathrm{H} \widetilde{\vb{h}}_{\vb{x},\vb u}|
}{
\|\widetilde{\vb{h}}_{\vb x,\vb y}\|\|\widetilde{\vb{h}}_{\vb x,\vb u}\|
}}
\le \varepsilon,\ \forall \vb u\in \mathcal U^{(\vb x)}_{k}
\right),
\label{eq:Q_def_main}
\end{equation}
that is, the probability that $\widetilde{\vb h}_{\vb x,\vb y}$ is sufficiently orthogonal to all channels in $\mathcal U^{(\vb x)}_{k}$. Consider the eigenvalue decomposition
\begin{equation}
\vb R_{\vb x,\vb y}
=
\vb U^{(r)}_{\vb x,\vb y}\vb\Lambda^{(r)}_{\vb x,\vb y}{\vb U^{(r)}_{\vb x,\vb y}}^\mathrm{H},
\label{eq:R_eig}
\end{equation}
where $r{=}\rank(\vb R_{\vb x,\vb y}){\le}M$, $\vb\Lambda^{(r)}_{\vb x,\vb y}$ contains the $r$ nonzero eigenvalues of $\vb R_{\vb x,\vb y}$ and $\vb U^{(r)}_{\vb x,\vb y}\in\mathbb C^{M\times r}$ contains the associated eigenvectors satisfying ${\vb U^{(r)\mathrm{H}}_{\vb x,\vb y}} \vb U^{(r)}_{\vb x,\vb y}=\vb I_r$. Using the Karhunen-Lo\`eve decomposition ~\cite{BayCroix2019KL} one gets 
\begin{equation}
\widetilde{\vb{h}}_{\vb x,\vb y}
=
\vb U^{(r)}_{\vb x,\vb y}\boldsymbol\xi,
\text{ with }
\boldsymbol\xi\sim\CN(\vb 0,\vb\Lambda^{(r)}_{\vb x,\vb y}) \in \mathbb C^r.
\label{eq:h_xi_main}
\end{equation}
Therefore, \eqref{eq:Q_def_main} can be written as
\begin{align} 
\mathbb P\left( \vb y \in \mathcal A^{(\vb x)}_{k+1} \mid \mathcal{U}_{k}^{(\vb x)}\right)&=\nonumber\\ &\hspace{-4cm}\int_{\mathbb C^r} \mathbf 1\left\{ \textstyle{\frac{|\boldsymbol\xi^\mathrm{H} {\vb{U}^{(r)}_{\vb x,\vb{y}}}^\mathrm{H} \widetilde{\vb{h}}_{\vb x,\vb{u}}|}{\|\boldsymbol\xi\|\|\widetilde{\vb{h}}_{\vb x,\vb{u}}\|}} \le \varepsilon,\ \forall {\vb{u} \in \mathcal{U}_{k}^{(\vb{x})}} \right\} \textstyle f_{\boldsymbol{\Xi}}\boldsymbol{(\xi)}d\boldsymbol{\xi}, \label{eq:Q_gaussian_integral_main} \end{align} where $ \textstyle f_{\boldsymbol\Xi}(\boldsymbol\xi)
{=}\left(\pi^r|\vb\Lambda^{(r)}_{\vb x,\vb y}|\right)^{-1}
e^{
-\boldsymbol\xi^\mathrm{H}{\vb\Lambda^{(r)}_{\vb x,\vb y}}^{-1}\boldsymbol\xi
}$ is the multivariate complex Gaussian pdf. Expression \eqref{eq:Q_gaussian_integral_main} is equivalent to the angular-central-Gaussian formulation \cite{ito2016cacg}, but is more convenient here since it preserves a simple Gaussian measure.

\subsection{Pmf of the size of $\mathcal U^{(\vb x)}$}
\label{subsec:greedy}

The construction of $\mathcal U^{(\vb x)}$ can be viewed as a stage-wise growth process. Once $k$ UEs have been selected, the probability that another UE can be added is $\mathbb P(\vb y\in\mathcal A^{(\vb x)}_{k+1}\mid\mathcal U^{(\vb x)}_{k})$ in \eqref{eq:Q_def_main}. The stage-$k$ continuation hazard, \emph{i.e.}, the conditional probability that the procedure can be extended beyond $k$ selected UEs given that stage $k$ was reached, is
\begin{equation}
\nu_{k,n}^{(\vb x)}(\varepsilon)
{=}
1{-}
\mathbb E
\!\left[
\left(
1{-}
\mathbb P( \vb y {\in} \mathcal A^{(\vb x)}_{k+1}
\mid \mathcal{U}_{k}^{(\vb x)})\right)^{n-k}
{\mid}
I^{(\vb x)}{\ge}k, n
\right].
\label{eq:selected_hazard_main}
\end{equation}
The expectation is with respect to $\vb y\sim\Unif(\mathcal V(\vb x))$ and to the channels in $\mathcal{\widetilde{H}}_k^{(\vb x)}$. 
Approximating the greedy construction as a sequence of stage-wise continuation events, the tail probability of reaching stage $i$ is
\begin{equation}
T_{i,n}^{(\vb x)}(\varepsilon)
=
\mathbb P(I^{(\vb x)}\ge i\mid N^{(\vb x)}=n)
\approx
\prod_{k=1}^{i-1} \nu_{k,n}^{(\vb x)}(\varepsilon),
\label{eq:Ain_selected_hazard_main}
\end{equation}
with $T_{1,n}^{(\vb x)}(\varepsilon)=1$. Hence, the groupe size pmf is
\begin{equation}
p_{i,n}^{(\vb x)}(\varepsilon)
=
\begin{cases}
T_{i,n}^{(\vb x)}(\varepsilon)- T_{i+1,n}^{(\vb x)}(\varepsilon), & 1\le i<S,\\[1mm]
T_{S,n}^{(\vb x)}(\varepsilon), & i=S.
\end{cases}
\label{eq:pin_selected_hazard_main}
\end{equation}
This yields a tractable product-form approximation of the UE grouping process using conditional continuation hazards.

\end{document}